\documentclass[11pt]{article}
\usepackage[T1]{fontenc}
\usepackage{lmodern}
\usepackage{microtype}
\usepackage[margin=1in]{geometry}
\usepackage{amsmath,amssymb}
\usepackage{booktabs}
\usepackage{array}
\usepackage{float}
\usepackage[section]{placeins}
\usepackage{graphicx}
\usepackage{xcolor}
\usepackage{listings}
\usepackage{caption}
\usepackage{enumitem}
\usepackage[authoryear,round]{natbib}
\usepackage[hidelinks]{hyperref}

\setlist{itemsep=2pt,topsep=4pt}
\newcommand{\pkg}[1]{\texttt{#1}}
\newcommand{\fn}[1]{\texttt{#1}}
\newenvironment{tablenotes}{\par\vspace{3pt}\begin{minipage}{0.97\linewidth}\footnotesize}{\end{minipage}}
\newcolumntype{L}[1]{>{\raggedright\arraybackslash}p{#1}}

\title{\pkg{ssiv}: Shift-Share Instrumental Variables in Python}
\author{Serik Iskakov\thanks{Center for Strategic Research, Astana, Kazakhstan;
\href{mailto:iskakovs@csr.kz}{\texttt{iskakovs@csr.kz}}. The package is
available at \url{https://github.com/iskakovs/ssiv}; the code that produces every number,
table and figure in this paper is distributed with it.}}
\date{Working paper, December 2026}

\begin{document}
\maketitle

\begin{abstract}
\noindent Shift-share (Bartik) instruments combine sector-level shocks with regional exposure
shares. Recent econometric work has shown that such instruments can identify causal effects
in two different ways, through many as-good-as-random shocks or through exogenous shares,
that conventional standard errors are too small, and that each route comes with its own
diagnostics; \citet{bhj2025} condense these results into two practical checklists. The
tools that implement them are spread over several R and Stata packages. This paper
describes \pkg{ssiv}, an open-source Python package that implements exposure-robust AKM and
AKM0 inference, shock-level estimation, Rotemberg weights, estimators that use the shares as
instruments, and the balance tests and shock summaries of both checklists, with formula
syntax, absorbed fixed effects and publication tables. We validate the package against 211
numbers published with ShiftShareSE, ssaggregate, \citet{gpss2020} and \citet{bhj2022}: 210
agree to the printed precision, and the remaining one differs by 0.05 in its last digit. On
the \citet{adh2013} data, both checklists take about forty lines of Python and run in a few
seconds.


\end{abstract}

\section{Introduction}\label{sec:intro}

A shift-share instrument averages a set of shocks $g_n$ with unit-specific exposure shares
$s_{\ell n}$, $z_\ell = \sum_n s_{\ell n} g_n$: national industry growth weighted by a
region's industry mix \citep{bartik1991,blanchardkatz1992}, or growth in Chinese imports by
industry weighted by local employment shares \citep{adh2013}. The construction is old and
widely used. What it identifies, and how to do inference with it, has been worked out only
recently. \citet{gpss2020} show that the shift-share instrument can be read as a particular
combination of the shares used as instruments, so that its validity can rest on exogenous
shares, and they introduce Rotemberg weights to find the shares that drive an estimate.
\citet{bhj2022} show that it can instead rest on many as-good-as-random shocks, with an
equivalent regression at the level of the shocks. \citet{akm2019} show that conventional
standard errors are too small because regions with similar shares have correlated errors,
and derive exposure-robust confidence intervals. \citet{bh2023} extend the shock-based
approach to nonrandom exposure. \citet{bhj2025} turn this literature into two checklists,
one for each identification argument, that list what an applied paper should compute and
report.

Following these checklists today means assembling several tools. AKM and AKM0 intervals
come from the R package ShiftShareSE \citep{shiftsharese}, which also has Stata and Matlab
versions. Shock-level estimation uses the Stata module ssaggregate
\citep{ssaggregate_stata} or its R port \citep{ssaggregate_r} to aggregate the data, followed
by a separate IV command. Rotemberg weights come from \pkg{bartik\_weight} in Stata or
\pkg{bartik.weight} in R \citep{bartikweight_stata,bartikweight_r}. Balance tests, shock
summaries and estimators that use all shares as instruments are left to general regression
commands such as \pkg{ivreg2} \citep{baum2007}. Each tool expects its own data layout (wide
or long shares, separate shock files) and has its own conventions for weights and
small-sample corrections. In R, the recent \pkg{ssBartik} package \citep{ssbartik} brings
these steps into one workflow and calls ShiftShareSE for exposure-robust inference. In
Python, to our knowledge, no package implemented these methods: general IV libraries such as
\pkg{linearmodels} \citep{linearmodels} and \pkg{pyfixest} \citep{pyfixest} estimate the
regressions, but not shift-share inference or diagnostics.

\pkg{ssiv} \citep{ssiv} fills this gap. It takes one data layout, a data frame of units, a
matrix of shares and a vector of shocks, and implements both checklists of \citet{bhj2025}
with its own code for every method: AKM and AKM0 inference, shock-level IV with
exposure-robust errors and the shift-share first-stage $F$, shock summaries and balance
tests, Rotemberg weights, 2SLS, LIML and Fuller estimators with all shares as instruments, and
helpers to build instruments. Estimators accept fixest-style formulas and absorb
high-dimensional fixed effects. The package depends only on NumPy and pandas
\citep{harris2020,mckinney2010}.

Because the package reimplements methods whose authors published their own software and
results, we validate it against those results. Section~\ref{sec:validation} compares
\pkg{ssiv} with 211 published numbers: the output of ShiftShareSE and ssaggregate on their
worked examples, the Rotemberg-weight tables of \citet{gpss2020}, and Tables~1, 3 and~4 of
\citet{bhj2022}. All but one agree to the printed precision. Section~\ref{sec:adh} then runs
both checklists on the \citet{adh2013} data. Two results illustrate why the checklists
matter. Controlling for the sum of shares by period, which the exogenous-shocks checklist
requires when shares are incomplete, moves the instrumental-variables estimate for total
employment from $-0.77$ to $-0.15$. And the two checklists reach different verdicts on the
same instrument: the shocks pass most of their tests, while the shares do not, as one would
expect if the design is driven by the shocks.

Section~\ref{sec:methods} summarises the methods, Section~\ref{sec:software} describes the
software, and Section~\ref{sec:impact} discusses its uses and limitations.

\section{Shift-share designs and what \pkg{ssiv} computes}\label{sec:methods}

\subsection{Setup}

Consider units $\ell = 1, \dots, L$ (regions, or region-periods in a panel), sectors
$n = 1, \dots, N$, and the model
\begin{equation}\label{eq:model}
  y_\ell = \beta x_\ell + w_\ell'\gamma + \varepsilon_\ell, \qquad
  z_\ell = \sum_{n=1}^N s_{\ell n} g_n,
\end{equation}
estimated by instrumental variables with weights $e_\ell$, where $w_\ell$ are controls and
the shares $s_{\ell n} \ge 0$ need not sum to one. A superscript $\perp$ denotes a variable
residualised on the controls (by weighted least squares). In a panel, \pkg{ssiv} takes one
share column per sector and period: a unit's row in period $t$ holds its period-$t$ shares
and zeros elsewhere, so that each column is one shock. The IV estimator is
$\hat\beta = \sum_\ell e_\ell z_\ell y_\ell^\perp / \sum_\ell e_\ell z_\ell x_\ell^\perp$.

\subsection{Exogenous shocks}

\citet{bhj2022} show that $\hat\beta$ equals the IV estimate of a regression at the level of
the shocks,
\begin{equation}\label{eq:shocklevel}
  \hat\beta = \frac{\sum_n s_n g_n \bar y_n^\perp}{\sum_n s_n g_n \bar x_n^\perp}, \qquad
  s_n = \frac{\sum_\ell e_\ell s_{\ell n}}{\sum_\ell e_\ell}, \qquad
  \bar v_n^\perp = \frac{\sum_\ell e_\ell s_{\ell n} v_\ell^\perp}{\sum_\ell e_\ell s_{\ell n}},
\end{equation}
that is, the regression of exposure-weighted averages of the outcome on those of the
treatment, instrumented by the shocks and weighted by average exposure $s_n$. The estimator
is consistent when the shocks are as good as randomly assigned given shock-level controls
$q_n$ (such as period indicators), when there are many of them and no shock carries a large
share of exposure. Conventional heteroskedasticity-robust or clustered errors of this
shock-level regression are exposure-robust. Shock-level controls enter the unit-level
regression as $\sum_n s_{\ell n} q_n$. When the shares do not sum to one, the instrument
contains $S_\ell \bar g$ with $S_\ell = \sum_n s_{\ell n}$, which is not as good as random
unless $S_\ell$ is controlled for; in a panel in which the mean shock differs by period, the
control is $S_{\ell t}$ interacted with period indicators \citep{bhj2025}.
\pkg{shock\_level\_iv} estimates \eqref{eq:shocklevel} with these controls, reports the
effective number of shocks $1/\sum_n \tilde s_n^2$ with $\tilde s_n = s_n/\sum_m s_m$, and
the ``SSIV first-stage $F$'' of \citet[Table~4]{bhj2022}: the squared exposure-robust
$t$-statistic of the first-stage coefficient of $x$ on $z$. \fn{shock\_summary},
\fn{balance\_shocks} and \fn{balance\_units} compute the remaining items of the checklist.

\citet{akm2019} derive exposure-robust inference from the same source of randomness, the
shocks, holding the shares fixed. For OLS of $y$ on a shift-share regressor $x$ with
residualised $\tilde x_\ell$, their variance estimator is
\begin{equation}\label{eq:akm}
  \hat V_{\mathrm{AKM}} = \frac{\sum_n \hat X_n^2 \hat R_n^2}{\left(\sum_\ell \tilde x_\ell^2\right)^2},
  \qquad \hat R_n = \sum_\ell s_{\ell n}\hat\varepsilon_\ell,
\end{equation}
where $\hat X_n$ are the coefficients of a regression of $\tilde x_\ell$ on the shares; IV
is analogous, and sums over sectors become sums over clusters of sectors when shocks are
correlated within groups. AKM0 imposes the null hypothesis when estimating the variance and
inverts the resulting test; its intervals need not be symmetric, and they cover better in
small samples in the simulations of \citet{akm2019}. \fn{reg\_ss} and \fn{ivreg\_ss} report both, next to
homoskedastic, heteroskedasticity-robust and clustered errors.

\subsection{Exogenous shares}

When identification rests on the shares, the shift-share instrument is one of many ways to
combine the share instruments $s_{\ell n}$. \citet{gpss2020} show that
\begin{equation}\label{eq:rotemberg}
  \hat\beta = \sum_n \hat\alpha_n \hat\beta_n, \qquad
  \hat\alpha_n = \frac{g_n \sum_\ell e_\ell s_{\ell n} x_\ell^\perp}
                      {\sum_m g_m \sum_\ell e_\ell s_{\ell m} x_\ell^\perp}, \qquad
  \hat\beta_n = \frac{\sum_\ell e_\ell s_{\ell n} y_\ell^\perp}{\sum_\ell e_\ell s_{\ell n} x_\ell^\perp},
\end{equation}
where $\hat\beta_n$ is the just-identified estimate with share $n$ as the only instrument
and the Rotemberg weights $\hat\alpha_n$ sum to one. Shares with large weights deserve
scrutiny: \fn{rotemberg} computes \eqref{eq:rotemberg}, sums weights over periods, and plots
$\hat\beta_n$ against the first-stage $F$ of each share; \fn{balance\_shares} tests whether
the influential shares predict pre-period outcomes. Under exogenous shares and homogeneous
effects, 2SLS, LIML \citep{andersonrubin1949} and Fuller's \citeyearpar{fuller1977}
estimator with all shares as instruments estimate the same parameter as the shift-share IV;
\fn{compare\_share\_estimators} reports them side by side with OLS and the overidentification
tests of \citet{sargan1958} and \citet{hansen1982}. With many shares relative to the number
of units, 2SLS is biased toward OLS \citep{bekker1994}, which the function notes.

Table~\ref{tab:checklists} lists the steps of both checklists with the functions that carry
them out.

\begin{table}[t]
\centering
\caption{The checklists of \citet{bhj2025} and the \pkg{ssiv} functions that carry them out}
\label{tab:checklists}
\small
\begin{tabular}{L{8.4cm}L{6.4cm}}
\toprule
Step & \pkg{ssiv} \\
\midrule
\multicolumn{2}{l}{\emph{Exogenous shocks}} \\
Control for shock-level confounders $q_n$ through $\sum_n s_{\ell n} q_n$ &
  \fn{share\_aggregate}; \fn{shock\_controls=} \\
With incomplete shares, control for their sum (by period in panels) &
  \fn{share\_sum(shares, by=period)}; \fn{IncompleteSharesWarning} \\
Describe the shocks: weights, effective numbers of shocks and clusters & \fn{shock\_summary} \\
Balance: shocks on sector characteristics; instrument on pre-period outcomes &
  \fn{balance\_shocks}, \fn{balance\_units} \\
Exposure-robust inference and first-stage $F$ & \fn{shock\_level\_iv}; \fn{ivreg\_ss} (AKM, AKM0) \\
Several instruments, interactions, spillovers & \fn{multi\_shock\_iv} \\
\midrule
\multicolumn{2}{l}{\emph{Exogenous shares}} \\
Controls for confounders of the shares & \fn{controls=}, \fn{absorb=} \\
Find the shares that drive the estimate (Rotemberg weights) & \fn{rotemberg}, \fn{.by()}, \fn{.plot()} \\
Balance tests for the influential shares & \fn{balance\_shares} \\
Sensitivity to how the shares are combined; overidentification &
  \fn{share\_iv}, \fn{compare\_share\_estimators} \\
\midrule
\multicolumn{2}{l}{\emph{Building the instrument}} \\
Long-format shares; levels to shares and shocks; leave-one-out shocks &
  \fn{shares\_from\_long}, \fn{from\_levels}, \fn{bartik\_leave\_out} \\
Shift-share averages of shift-share variables; recentring \citep{bh2023} &
  \fn{compound\_shares}, \fn{recenter} \\
\bottomrule
\end{tabular}
\end{table}

\section{Software description}\label{sec:software}

\subsection{Interface}

Every estimator takes a pandas data frame of units, a share matrix with one row per unit
(a data frame whose columns are labelled by sector, or an array), and, where the shocks are
needed, a series of shocks. Labelled shocks are aligned to the share columns by label, with
an error that names the missing labels. The model is given either as keywords or as a
formula in the syntax of \pkg{fixest} and \pkg{pyfixest}, \verb!"y ~ controls | fixed effects | x ~ z"!,
with \verb!C(v)! or \verb!i(v)! for categorical controls, \verb!0! to drop the intercept and
\verb!a^b! for interacted fixed effects. Results are objects that print a summary, hold
their numbers in attributes and data frames, and export to \LaTeX{} and Markdown;
\fn{regression\_table} puts several models side by side. Table~\ref{tab:akm} below is its
output, unedited.

\subsection{Implementation}

The package is about 4{,}000 lines of Python organised by task: unit-level regressions with
AKM inference (\fn{inference}), shock-level estimation and diagnostics (\fn{shocklevel},
\fn{diagnostics}), Rotemberg weights and share estimators (\fn{rotemberg}, \fn{shareiv}),
several instruments (\fn{multi}), instrument construction (\fn{instrument}), formulas and
tables. Computation uses dense NumPy linear algebra: weighted residualisation by QR
decomposition, and the AKM variance \eqref{eq:akm} through the share coefficients
$\hat X_n$. High-dimensional fixed effects are removed by weighted alternating projections
\citep{gaure2013}; with two sets of fixed effects the degrees of freedom are exact, from the
connected components of the bipartite graph of levels, and fixed effects nested within
clusters are not counted in cluster corrections, as in \pkg{reghdfe} and \pkg{fixest}.
Collinear columns are dropped in order with the rule of R's \fn{lm} (a column is dropped
when its residual on the preceding columns is below $10^{-7}$ of its norm); AKM inference
drops collinear sectors in the same way and warns when the remaining share matrix is badly
conditioned.

Small-sample corrections follow the conventions of the published software, so that results
can be compared: shock summaries use Stata's analytic-weight standard deviations and
percentiles, and shock-level regressions can apply Stata's \fn{regress} corrections
(\fn{small\_sample="stata"}) or none. LIML and Fuller standard errors use the sandwich in
which both the bread and the scores are built from $(I - \kappa M_Z)x$; \pkg{linearmodels}
builds the scores from $P_Z x$, so the two differ when $\kappa$ is far from one. Neither is
valid under many-instrument asymptotics.

\subsection{Guarding against common mistakes}

Shift-share data invite a few recurring errors, and \pkg{ssiv} checks for them. It warns
(\fn{ShareDataWarning}) about missing or negative shares and rows that sum to more than one,
which usually means percentages instead of fractions. It warns
(\fn{IncompleteSharesWarning}) when shares do not sum to a constant and their sum is not
among the controls, the omission that Section~\ref{sec:shocks} shows to matter. It checks
that a named instrument column equals the shares times the shocks. Results carry notes when
the shift-share first-stage $F$ is below 10, when the effective number of shocks is below 20,
and when controls collinear with fixed effects or shares without variation were dropped.

\subsection{Quality assurance}

The test suite has 138 tests and covers 96\% of the code; it passes with the oldest
supported dependencies (Python 3.11, NumPy 1.24, pandas 2.0) and the newest (Python 3.14,
NumPy 2.5, pandas 3.1). Besides unit tests and simulations, a continuous-integration job
downloads the public replication files of the original authors and checks every number of
Section~\ref{sec:validation}. The documentation
(\url{https://iskakovs.github.io/ssiv/}) has a page per checklist, recipes for panels,
fixed effects and several instruments, and a notebook that runs in Google Colab. Each release
is archived on Zenodo.

\subsection{Development}

The package was written with the assistance of Claude Opus 5.5, a large language model
developed by Anthropic, which wrote most of the code, tests and documentation under the
author's direction. The author chose the scope, the methods and the published
targets, reviewed the code, and checked the results against the published numbers of
Section~\ref{sec:validation}; that validation, rather than the provenance of the code, is
the basis for trusting it.

\section{Validation against published results}\label{sec:validation}

Table~\ref{tab:validation} lists the published numbers \pkg{ssiv} reproduces. The targets
are the printed output of ShiftShareSE on its vignette example, the worked examples in the
documentation of the R port of ssaggregate, the output of \fn{bw()} in \pkg{bartik.weight} and
the summary table of Rotemberg weights in the replication files of \citet{gpss2020}, and
Tables~1, 3 and~4 of \citet{bhj2022}. A number agrees when it equals the published one to the
precision printed. Reproducing some of them requires the convention of the original software:
ssaggregate normalises average exposures to sum to one, \pkg{fixest} scales variances by
$n/(n-K)$ and counts two ``missing industry'' rows, the industry-level balance tests of
\citet[Table~3, Panel~A]{bhj2022} use Stata's \fn{regress} corrections, and their
industry-fixed-effects column applies the usual cluster correction without counting the
fixed effects, which are nested within 3-digit industries.

\begin{table}[t]
\centering
\caption{Published numbers reproduced by \pkg{ssiv}}\label{tab:validation}
\small
\begin{tabular}{>{\raggedright\arraybackslash}p{3.3cm}>{\raggedright\arraybackslash}p{6.2cm}>{\raggedright\arraybackslash}p{3.3cm}r}
\toprule
Source & Quantities & Precision & Agree \\
\midrule
ShiftShareSE vignette & Estimates, SEs and CIs: homoskedastic, EHW, clustered, AKM, AKM0 & 7 significant digits & 48/48 \\
ssaggregate examples & Shock-level aggregates, IV, reduced form, balance & printed digits (7) & 38/38 \\
GPSS bw() example & Rotemberg weights and per-industry estimates & 3 significant digits / 3 decimals & 36/36 \\
GPSS summary table & Weights by sign and period, top industries & 3 decimals & 24/24 \\
BHJ (2022) Table 1 & Shock summary statistics & printed (1--3 decimals) & 20/20 \\
BHJ (2022) Table 3 & Industry- and region-level balance & 3 decimals & 24/24 \\
BHJ (2022) Table 4 & Shift-share IV estimates, SEs, first-stage $F$ & 3 decimals; $F$ to 1 & 20/21 \\
\midrule
Total & & & 210/211 \\
\bottomrule
\end{tabular}

\begin{tablenotes}
\emph{Notes:} ``Agree'' counts the computed numbers equal to the published ones at the
printed precision. Sources: ShiftShareSE vignette \citep{shiftsharese}; README of the R port
of ssaggregate \citep{ssaggregate_r}; \fn{bw()} example and \texttt{rotemberg\_summary\_adh}
table in the replication files of \citet{gpss2020} \citep{bartikweight_stata}; Tables 1, 3
and 4 of \citet{bhj2022}. All use the \citet{adh2013} data.
\end{tablenotes}
\end{table}

Of 211 numbers, 210 agree. The exception is the first-stage $F$ of column~4 of
\citet[Table~4]{bhj2022}, which \pkg{ssiv} computes as 272.35 against a printed 272.4; the
coefficient and standard error of that column, and all other $F$-statistics, agree.
Table~\ref{tab:bhj4} shows that table in detail. Its columns differ in how non-manufacturing
employment is treated, in the share-sum controls, and in the regional, sector-group and
industry controls; each is a call of \fn{shock\_level\_iv} with the corresponding controls.

\begin{table}[t]
\centering
\caption{Shift-share IV estimates of \citet[Table~4]{bhj2022}, published and from \pkg{ssiv}}
\label{tab:bhj4}
\footnotesize
\setlength{\tabcolsep}{4.5pt}
\begin{tabular}{lccccccc}
\toprule
 & (1) & (2) & (3) & (4) & (5) & (6) & (7) \\
\midrule
Coefficient, BHJ & $-$0.596 & $-$0.489 & $-$0.267 & $-$0.314 & $-$0.310 & $-$0.290 & $-$0.432 \\
\quad ssiv & $-$0.5964 & $-$0.4886 & $-$0.2667 & $-$0.3139 & $-$0.3100 & $-$0.2904 & $-$0.4323 \\
Standard error, BHJ & 0.114 & 0.100 & 0.099 & 0.107 & 0.134 & 0.129 & 0.205 \\
\quad ssiv & 0.1140 & 0.1001 & 0.0992 & 0.1072 & 0.1345 & 0.1288 & 0.2046 \\
SSIV first-stage $F$, BHJ & 185.6 & 166.7 & 123.6 & 272.4 & 64.6 & 63.3 & 27.6 \\
\quad ssiv & 185.59 & 166.73 & 123.64 & 272.35 & 64.59 & 63.29 & 27.61 \\
\midrule
Non-manufacturing as zero shocks & \checkmark &  &  &  &  &  &  \\
Share sum $\times$ period &  &  & \checkmark & \checkmark & \checkmark & \checkmark & \checkmark \\
ADH regional controls & \checkmark & \checkmark & \checkmark &  & \checkmark & \checkmark & \checkmark \\
Sector-group shares &  &  &  &  & \checkmark &  &  \\
Industry covariates &  &  &  &  &  & \checkmark &  \\
Industry fixed effects &  &  &  &  &  &  & \checkmark \\
\midrule
Industry-periods & 796 & 794 & 794 & 794 & 794 & 794 & 794 \\
\bottomrule
\end{tabular}

\begin{tablenotes}
\emph{Notes:} Effect of import exposure on the change in the manufacturing employment share
of the working-age population, 722 commuting zones in two periods (1{,}444 observations),
weighted by population. Standard errors are exposure-robust, clustered by 3-digit SIC,
without small-sample correction except in column~7, where they carry the usual cluster
correction without counting the industry fixed effects. All columns include period effects at
the shock level. Column~1 adds a zero shock for non-manufacturing in each period.
\end{tablenotes}
\end{table}

\section{Both checklists on the Autor, Dorn and Hanson data}\label{sec:adh}

\citet{adh2013} estimate the effect of Chinese import competition on US local labour
markets. The units are 722 commuting zones observed over 1990--2000 and 2000--2007, the
treatment $x$ is the growth of US imports from China per worker, and the instrument uses the
growth of Chinese imports into eight other high-income countries, apportioned to commuting
zones by their lagged industry employment shares. We use two public versions of the data:
the copy distributed with ShiftShareSE, with 770 industry-period share columns and the
controls of \citet{akm2019}, and the replication files of \citet{bhj2022}, with shocks for
397 manufacturing industries per period (794 industry-periods), industry characteristics and
pre-period outcomes. Regressions are weighted by commuting-zone population.

\subsection{Inference}

Table~\ref{tab:akm} reproduces column~1 of Table~V in \citet{akm2019}: the first stage,
reduced form and IV estimates for the change in the employment share of the working-age
population, with five kinds of standard errors. The AKM error of the IV estimate (0.240) is
more than twice the homoskedastic one (0.107) and more than a third larger than the
state-clustered one (0.176); the AKM0 interval, $[-1.69, -0.39]$, is asymmetric around $-0.77$. All numbers equal
the ShiftShareSE output to seven significant digits.

\begin{table}[t]
\centering
\caption{Exposure-robust inference: \fn{reg\_ss} and \fn{ivreg\_ss} on the ShiftShareSE data}
\label{tab:akm}
\small
\begin{tabular}{lccc}
\toprule
 & First stage & Reduced form & 2SLS \\
\midrule
Instrument & 0.631 & $-$0.489 &  \\
\quad SE: Homoskedastic & (0.027) & (0.063) &  \\
\quad SE: Robust (EHW) & (0.087) & (0.112) &  \\
\quad SE: Clustered & (0.091) & (0.076) &  \\
\quad SE: AKM & (0.053) & (0.164) &  \\
Import exposure &  &  & $-$0.774 \\
\quad SE: Homoskedastic &  &  & (0.107) \\
\quad SE: Robust (EHW) &  &  & (0.165) \\
\quad SE: Clustered &  &  & (0.176) \\
\quad SE: AKM &  &  & (0.240) \\
\midrule
95\% CI (AKM0) & [0.538, 0.838] & [$-$1.237, $-$0.240] & [$-$1.690, $-$0.389] \\
\midrule
Observations & 1,444 & 1,444 & 1,444 \\
Sectors & 770 & 770 & 770 \\
\bottomrule
\end{tabular}
\begin{tablenotes}
\emph{Notes:} Output of \fn{regression\_table}, unedited. Outcome: change in the employment
share of the working-age population; controls as in \citet[Table~V, column~1]{akm2019},
including the lagged manufacturing share and Census division effects. Clustered errors are
by state; AKM and AKM0 cluster sectors by 3-digit SIC.
\end{tablenotes}
\end{table}

\subsection{The exogenous-shocks checklist}\label{sec:shocks}

\paragraph{Incomplete shares.} Manufacturing shares sum to 0.26 of employment on average in
the first period and 0.22 in the second, and the exposure-weighted mean shock rises from 3.7 in
the 1990s to 12.7 in the 2000s.
The specification of Table~\ref{tab:akm} controls for the lagged manufacturing share, but
not for its interaction with the period. \pkg{ssiv} flags this with an
\fn{IncompleteSharesWarning}. Adding the share sum by period, built by
\fn{share\_sum(shares, by=period)}, moves the shock-level IV estimate from $-0.77$ to $-0.15$,
and the 95\% interval now includes zero (Table~\ref{tab:incomplete}). The same control
moves the estimate for manufacturing employment from $-0.49$ to $-0.27$ in
\citet[Table~4, columns 2 and 3]{bhj2022} (Table~\ref{tab:bhj4}).

\begin{table}[t]
\centering
\caption{The share-sum control: shock-level IV for total employment, ShiftShareSE data}
\label{tab:incomplete}
\small
\begin{tabular}{lcc}
\toprule
 & Controls of Table~\ref{tab:akm} & Adding share sum $\times$ period \\
\midrule
Import exposure & $-$0.774 & $-$0.148 \\
 & (0.219) & (0.122) \\
95\% CI & [$-$1.20, $-$0.35] & [$-$0.39, 0.09] \\
SSIV first-stage $F$ & 177.3 & 130.9 \\
\texttt{IncompleteSharesWarning} & yes & no \\
\bottomrule
\end{tabular}

\begin{tablenotes}
\emph{Notes:} \fn{shock\_level\_iv} with the controls of Table~\ref{tab:akm}; errors
exposure-robust, clustered by 3-digit SIC. The right column adds the sum of shares interacted
with period indicators. The data contain the instrument but not the shocks, which
\fn{recover\_shocks} recovers from the shares and the instrument.
\end{tablenotes}
\end{table}

\paragraph{The shocks and their balance.} Table~\ref{tab:shocks} reports the remaining steps
on the BHJ data, with the controls of their preferred specification (share sum, share sum by
period, regional controls). The 794 shocks have an effective number of 191.6, or 58.4 when
counted as 3-digit industry groups, and no industry carries more than 3.5\% of exposure, so a
shock-level law of large numbers is plausible. This depends on leaving non-manufacturing out:
treating it as one more industry with a zero shock in each period leaves an effective number
of 3.5 shocks (\citealp[Table~1]{bhj2022}; \fn{shock\_summary} reproduces both). None of the
five industry characteristics is predicted by the shocks at the 5\% level (Panel~B). At the
regional level, two of seven variables are: the foreign-born share and manufacturing growth
in the 1970s (Panel~C), a reason for the regional controls and for care with pre-trends. The
estimate of the preferred specification is $-0.267$ with an exposure-robust standard error of
0.099 and a first-stage $F$ of 123.6 (Table~\ref{tab:bhj4}, column~3).

\begin{table}[t]
\centering
\caption{Exogenous-shocks checklist on the BHJ data}\label{tab:shocks}
\small
\begin{tabular}{lcc}
\toprule
\multicolumn{3}{l}{\emph{Panel A. The shocks (\texttt{shock\_summary})}} \\
 & Shocks & Residualised on period \\
\midrule
Mean & 7.37 & \\
Standard deviation & 20.92 & 20.44 \\
Interquartile range & 6.61 & 6.11 \\
Effective number of shocks & 191.6 & \\
Effective number of SIC3 clusters & 58.4 & \\
Largest weight: industry & 0.035 & \\
Largest weight: SIC3 group & 0.066 & \\
Industry-periods / SIC3 groups & 794 / 136 & \\
\midrule
\multicolumn{3}{l}{\emph{Panel B. Industry-level balance (\texttt{balance\_shocks})}} \\
 & Coefficient & SE \\
\midrule
Production workers' share of employment, 1991 & $-$0.011 & (0.012) \\
Ratio of capital to value added, 1991 & $-$0.007 & (0.019) \\
Log real wage (2007 USD), 1991 & $-$0.005 & (0.022) \\
Computer investment / total investment, 1990 & 0.750 & (0.465) \\
High-tech equipment / total investment, 1990 & 0.532 & (0.296) \\
\midrule
\multicolumn{3}{l}{\emph{Panel C. Regional balance and pre-trends (\texttt{balance\_units})}} \\
 & Coefficient & SE \\
\midrule
Share of college-educated population & 0.915 & (1.196) \\
Share of foreign-born population & 2.920 & (0.952) \\
Share of employment among women & $-$0.159 & (0.521) \\
Share of employment in routine occupations & $-$0.302 & (0.272) \\
Average offshorability index & 0.087 & (0.075) \\
Manufacturing employment growth, 1970s & 0.543 & (0.227) \\
Manufacturing employment growth, 1980s & 0.055 & (0.187) \\
\bottomrule
\end{tabular}

\begin{tablenotes}
\emph{Notes:} Panel~A: importance-weighted statistics of the 794 industry-period shocks,
Stata analytic-weight conventions. Panel~B: regression of each industry characteristic on the
shock and period effects, weighted by average exposure, shock in standard-deviation units,
errors clustered by 3-digit SIC with Stata small-sample corrections. Panel~C: regression of
each regional variable on the instrument (in standard-deviation units) with period effects
and share-sum controls; exposure-robust errors from the equivalent shock-level regression.
The entries equal \citet[Tables~1 and~3]{bhj2022}.
\end{tablenotes}
\end{table}

\subsection{The exogenous-shares checklist}\label{sec:shares}

\begin{figure}[t]
\centering
\includegraphics[width=0.72\textwidth]{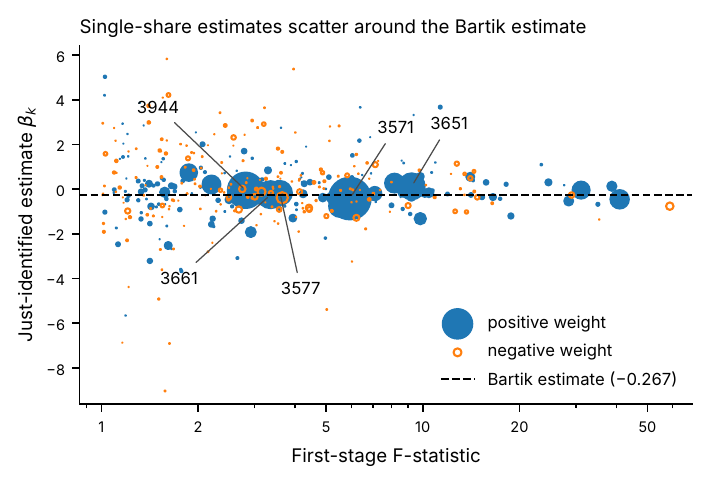}
\caption{Just-identified estimate of each industry-period share against its first-stage $F$
(log scale), for the 388 shares with $F \ge 1$ out of 794, from \fn{RotembergResult.plot}.
Marker area is proportional to the absolute Rotemberg weight; open markers have negative
weights. The dashed line is the shift-share IV estimate. Labelled points are the five largest
weights, all in the 2000s. Specification of Table~\ref{tab:bhj4}, column~3.}
\label{fig:rotemberg}
\end{figure}

The same instrument can be examined as a combination of 794 share instruments
(Table~\ref{tab:rotemberg} and Figure~\ref{fig:rotemberg}).\footnote{In this section the
share sums are built from the share matrix with \fn{share\_sum}. The interaction of the share
sum with the period stored in the BHJ files equals its exact value only to single precision
(the largest difference is $2.8\times10^{-8}$). That is enough for one share column, which is
collinear with the controls up to rounding, to pass the default collinearity rule and enter
the share estimators as an instrument made of rounding noise. The Bartik and Rotemberg results
are unaffected.} Five industries carry 63\% of the weight: electronic computers, games and
toys, household audio and video equipment, telephone apparatus and computer peripherals, the
same five as in \citet{gpss2020}. The 2000s carry 85\% of the weight, and 191 industries have
negative weights summing to $-0.14$. The just-identified estimates of the top five range from
$-0.42$ to $0.30$.

\begin{table}[t]
\centering
\caption{Exogenous-shares checklist: Rotemberg weights and balance of the influential shares}
\label{tab:rotemberg}
\small
\begin{tabular}{lrrr}
\toprule
\multicolumn{4}{l}{\emph{Panel A. Industries with the largest weights (\texttt{rotemberg}, summed over periods)}} \\
Industry (SIC) & Weight $\hat\alpha_k$ & Shock $g_k$ & Estimate $\hat\beta_k$ \\
\midrule
3571 Electronic computers & 0.197 & 185.6 & $-$0.419 \\
3944 Games, toys and children's vehicles & 0.171 & 238.1 & $-$0.048 \\
3651 Household audio and video equipment & 0.105 & 168.2 & 0.302 \\
3661 Telephone and telegraph apparatus & 0.083 & 92.9 & $-$0.253 \\
3577 Computer peripheral equipment, n.e.c. & 0.075 & 35.0 & $-$0.202 \\
\midrule
Sum of the five largest weights & 0.631 & & \\
Sum of negative weights (191 industries) & $-$0.145 & & \\
Weight of the 2000s & 0.846 & & \\
Bartik estimate $\sum_k \hat\alpha_k \hat\beta_k$ & & & $-$0.267 \\
\midrule
\multicolumn{4}{l}{\emph{Panel B. Do the largest-weight shares predict pre-trends? (\texttt{balance\_shares})}} \\
Share of industry, 2000s period & 1970s growth & 1980s growth & \\
\midrule
3571 Electronic computers & 48.8 (18.3) & 22.6 (20.9) & \\
3944 Games, toys and children's vehicles & $-$17.6 (22.8) & $-$17.4 (18.6) & \\
3661 Telephone and telegraph apparatus & 36.0 (32.0) & 37.8 (26.2) & \\
\bottomrule
\end{tabular}

\begin{tablenotes}
\emph{Notes:} Panel~A: Rotemberg weights of the 794 industry-period shares for the
specification of Table~\ref{tab:bhj4}, column~3, summed over the two periods by industry;
$g_k$ and $\hat\beta_k$ are weight-weighted averages over periods. Panel~B: coefficient (and
standard error) of a regression of pre-period manufacturing employment growth on one share,
with the same controls, errors clustered by commuting zone. Shares are fractions, so the
coefficients are large.
\end{tablenotes}
\end{table}

The checklist then asks whether the influential shares are balanced and whether the way of
combining them matters. The share of electronic computers predicts manufacturing growth in
the 1970s (Table~\ref{tab:rotemberg}, Panel~B; $p = 0.008$), the only one of six tests to
reject. Table~\ref{tab:shareest} compares estimators. With 774 usable shares as instruments
for 1{,}444 observations, 2SLS ($-0.064$) is close to OLS ($-0.049$), as theory predicts
with many instruments, and LIML and Fuller are uninformative. Grouping the shares into 2-digit
industries by period leaves 38 instruments; 2SLS is then $-0.27$ and LIML $-0.94$ with a wide
interval, and the clustered overidentification test rejects ($p \approx 10^{-9}$). Under
exogenous shares and homogeneous effects these estimators would agree.

\begin{table}[t]
\centering
\caption{Ways of combining the shares: \fn{compare\_share\_estimators}}\label{tab:shareest}
\small
\begin{tabular}{lccc}
\toprule
Estimator & Coefficient & SE & 95\% CI \\
\midrule
\multicolumn{4}{l}{\emph{Panel A. Industry-period shares (774 instruments)}} \\
OLS & $-$0.049 & (0.037) & [$-$0.12, 0.02] \\
Shift-share IV (Bartik) & $-$0.267 & (0.081) & [$-$0.43, $-$0.11] \\
2SLS & $-$0.064 & (0.039) & [$-$0.14, 0.01] \\
LIML & $-$2.771 & (31.883) & [$-$65.26, 59.72] \\
Fuller ($a=1$) & $-$2.729 & (30.891) & [$-$63.27, 57.82] \\
Sargan test, $p$-value & \multicolumn{3}{l}{$1.2\times 10^{-20}$} \\
Hansen $J$ test (clustered), $p$-value & \multicolumn{3}{l}{not computable: more instruments than clusters} \\
\midrule
\multicolumn{4}{l}{\emph{Panel B. Shares summed to 2-digit SIC $\times$ period (38 instruments)}} \\
2SLS & $-$0.266 & (0.086) & [$-$0.44, $-$0.10] \\
LIML & $-$0.937 & (0.651) & [$-$2.21, 0.34] \\
Fuller ($a=1$) & $-$0.926 & (0.636) & [$-$2.17, 0.32] \\
Sargan test, $p$-value & \multicolumn{3}{l}{$3.0\times 10^{-30}$} \\
Hansen $J$ test (clustered), $p$-value & \multicolumn{3}{l}{$1.3\times 10^{-9}$} \\
\bottomrule
\end{tabular}

\begin{tablenotes}
\emph{Notes:} Specification of Table~\ref{tab:bhj4}, column~3. Errors are conventional,
clustered by commuting zone; they are not exposure-robust, and the LIML and Fuller errors are
not valid with many instruments. Panel~B sums the shares within 2-digit SIC industries and
periods; its rows use only the share instruments. The Sargan test over-rejects with many
instruments.
\end{tablenotes}
\end{table}

\subsection{Reading the two checklists together}

The checklists are not two robustness checks of one estimate; they test two different
arguments for the same instrument. On these data the exogenous-shocks argument passes most
of its tests: many effective shocks, balanced industry characteristics, a strong first
stage, with regional imbalance in two variables that the controls address. The
exogenous-shares argument does not: an influential share predicts pre-trends, and the
estimators that should agree under it do not. This is the pattern one expects if the
variation comes from the shocks, as \citet{bhj2022} argue for this application, and it is
the kind of evidence \citet{bhj2025} ask applied papers to report.

\subsection{The code}

Listing~\ref{lst:code} is the complete program for both checklists, from the BHJ files to a
\LaTeX{} table. It runs in about five seconds on a two-core cloud machine; the full
replication of this paper, with every validation, takes about ten. Table~\ref{tab:tools}
lists the tools the same analysis requires in R or Stata.

\begin{lstlisting}[caption={Both checklists on the Autor, Dorn and Hanson data with
\pkg{ssiv}.},label={lst:code},float=tp]
import pandas as pd

import ssiv

# BHJ's replication files for Autor, Dorn and Hanson (2013), in the folder bhj/
df = pd.read_stata("bhj/location_level.dta")  # 722 commuting zones x 2 periods
long = pd.read_stata("bhj/Lshares.dta")  # zone x period x industry shares
shk = pd.read_stata("bhj/shocks.dta")  # industry x period shocks g
sic3 = pd.read_stata("bhj/industries.dta").set_index("sic87dd")["sic3"]
for t in (long, shk):
    t["cell"] = t.year.astype(int).astype(str) + "_" + t.sic87dd.astype(int).astype(str)
shk = shk.set_index("cell")
shares = ssiv.shares_from_long(long, unit=["czone", "year"], sector="cell",
                               share="ind_share", data=df)[shk.index]
g, period = shk.g, (shk.year == 2000).astype(float)  # shocks, period indicator
clusters = shk.sic87dd.map(sic3).to_numpy()  # 3-digit SIC groups of shocks
sums = ssiv.share_sum(shares, by=df.year.astype(int))  # incomplete shares: sum by period
df = df.join(sums)
controls = [*sums.columns, "t2", "reg_midatl", "reg_encen", "reg_wncen", "reg_satl",
            "reg_escen", "reg_wscen", "reg_mount", "reg_pacif", "l_sh_popedu_c",
            "l_sh_popfborn", "l_sh_empl_f", "l_sh_routine33", "l_task_outsource"]
fml = "y ~ " + " + ".join(controls) + " | x ~ z"
design = dict(shares=shares, shocks=g, weights="wei")

# Exogenous shocks: describe the shocks, test balance, estimate at the shock level
shock_kw = dict(shock_controls=period, sector_cluster=clusters)
summary = ssiv.shock_summary(shares, g, weights=df.wei, **shock_kw)
industry_balance = ssiv.balance_shocks(shares, g, shk[["prode_share1991", "cap_va1991"]],
                                       weights=df.wei, **shock_kw)
pretrends = ssiv.balance_units(df, ["y1970", "y1980"], controls=controls[:3],
                               shock_constant=True, **design, **shock_kw)
iv = ssiv.shock_level_iv(df, fml, shock_constant=True, **design, **shock_kw)

# Exogenous shares: Rotemberg weights, balance of the top shares, other estimators
rot = ssiv.rotemberg(df, fml, **design)
top_industries = rot.by(shk.sic87dd.astype(int)).top(5)  # weights summed over periods
share_balance = ssiv.balance_shares(df, ["y1970", "y1980"], shares=shares,
                                    sectors=rot.top(3).index, controls=controls,
                                    weights="wei", region_cluster="czone")
estimators = ssiv.compare_share_estimators(df, fml, region_cluster="czone", **design)

for result in (summary, industry_balance, pretrends, top_industries, share_balance,
               estimators):
    print(result)
print(ssiv.regression_table([iv], format="latex"))
\end{lstlisting}

\begin{table}[t]
\centering
\caption{The same analysis with existing R and Stata tools}\label{tab:tools}
\small
\begin{tabular}{L{4.6cm}L{5.0cm}L{5.0cm}}
\toprule
Task & R / Stata & \pkg{ssiv} \\
\midrule
AKM and AKM0 intervals & ShiftShareSE (R; Stata and Matlab versions) & \fn{reg\_ss}, \fn{ivreg\_ss} \\
Shock-level aggregation & ssaggregate (Stata; R port) & \fn{aggregate} \\
Shock-level IV, exposure-robust errors & an IV command on the aggregated data & \fn{shock\_level\_iv} \\
Effective numbers of shocks, balance tests & regressions on the aggregated data & \fn{shock\_summary}, \fn{balance\_*} \\
Rotemberg weights & bartik\_weight (Stata), bartik.weight (R) & \fn{rotemberg} \\
2SLS, LIML, Fuller with all shares; $J$ tests & ivreg2 (Stata) & \fn{compare\_share\_estimators} \\
High-dimensional fixed effects & reghdfe (Stata), fixest (R) & \fn{absorb=} \\
\bottomrule
\end{tabular}
\begin{tablenotes}
\emph{Notes:} In R, \pkg{ssBartik} \citep{ssbartik} combines several of these steps and uses
ShiftShareSE for exposure-robust inference.
\end{tablenotes}
\end{table}

\section{Impact and limitations}\label{sec:impact}

\pkg{ssiv} makes the modern shift-share toolkit available where much empirical work is now
done, in Python data pipelines, without moving data between languages. Because the checklists
are functions, reporting their diagnostics costs a few lines, and a referee or student can run
them on published data. The validation tables are also a resource for developers of other
implementations: they record which conventions reproduce which published numbers.

The package has limits. Share matrices are dense, so memory grows with units times sectors;
a design with thousands of regions and tens of thousands of products needs sparse storage,
which \pkg{ssiv} does not yet support. Models are linear. Inference for the estimators that
use all shares as instruments is conventional; many-instrument-robust errors are not
implemented, which is why Table~\ref{tab:shareest} can only show that the estimators
disagree. Recentring \citep{bh2023} is supported through user-supplied counterfactual shock
draws, not a model of the shock process. The package is young (version 0.4.0) and has one
maintainer.

\section{Conclusion}\label{sec:conclusion}

\pkg{ssiv} implements exposure-robust inference, shock-level estimation, Rotemberg weights and
the diagnostics of both shift-share checklists in one Python package, and reproduces 210 of
211 published numbers from the original authors' software and papers. On the
\citet{adh2013} data it runs both checklists in about forty lines and shows why they are worth
running: the share-sum control changes the estimate for total employment by a factor of five,
and the two identification arguments receive different support from the same data.

\section*{Code and data availability}

The package is at \url{https://github.com/iskakovs/ssiv} (MIT licence), on PyPI
(\verb!pip install ssiv!), and archived on Zenodo (\url{https://doi.org/10.5281/zenodo.24291795}).
The files \texttt{replicate.py} and \texttt{listing.py}, distributed with this paper, produce
every number, table and figure; \texttt{replicate.py} also writes the comparison of each
computed number with its published value. The data are public: the ShiftShareSE package data,
the files of \citet{bhj2022} as distributed with the R port of ssaggregate, and the
replication files of \citet{gpss2020}; scripts in the repository download them.

\appendix
\section{Code metadata}

\begin{table}[H]
\centering
\small
\begin{tabular}{lL{4.3cm}L{8.6cm}}
\toprule
Nr. & Code metadata description & \\
\midrule
C1 & Current code version & 0.4.0 \\
C2 & Permanent link to code & \url{https://github.com/iskakovs/ssiv} \\
C3 & Permanent link to archive & \url{https://doi.org/10.5281/zenodo.24291795} \\
C4 & Legal code licence & MIT \\
C5 & Code versioning system & git \\
C6 & Languages, tools and services & Python; NumPy, pandas; matplotlib (optional); pytest; GitHub Actions; MkDocs \\
C7 & Requirements & Python $\ge$ 3.11, NumPy $\ge$ 1.24, pandas $\ge$ 2.0; \verb!pip install ssiv! \\
C8 & Documentation & \url{https://iskakovs.github.io/ssiv/} \\
C9 & Support & \url{https://github.com/iskakovs/ssiv/issues} \\
\bottomrule
\end{tabular}
\end{table}

\section*{Declaration of generative AI and AI-assisted technologies in the manuscript
preparation process}

The author independently developed the \pkg{ssiv} package, conducted 
the analyses, and prepared the manuscript. Generative AI-assisted tools 
were used exclusively for minor language and editorial improvements. 
The author reviewed all content and takes full responsibility for the 
accuracy, originality, and integrity of the software and the publication.

\bibliographystyle{plainnat}
\bibliography{references}

\end{document}